\documentclass[10pt,a4paper,twocolumn]{article}

\usepackage[utf8]{inputenc}
\usepackage[T1]{fontenc}
\usepackage{lmodern}
\usepackage[english]{babel}
\usepackage[left=1.7cm,right=1.7cm,top=2cm,bottom=2.2cm,columnsep=0.7cm]{geometry}
\usepackage{amsmath,amssymb}
\usepackage{graphicx}
\usepackage[font=small,labelfont=bf]{caption}
\usepackage{authblk}
\usepackage[raggedright]{titlesec}
\usepackage[super,sort&compress,comma]{natbib}
\usepackage[colorlinks=true,allcolors=blue]{hyperref}

\newcommand{\doi}[1]{\href{https://doi.org/#1}{\nolinkurl{#1}}}

\hypersetup{
  pdftitle={A Soft Mechanochromic Hydrogel Sensor for Space- and Time-Resolved Pressure Measurements},
  pdfauthor={Matteo Milani, Milena Lama, Natan Janke, Philippe Bourrianne, Victoria Waltz, Odile Aubrun, Gustavo S. Luengo, Roberto Santoprete, Jian Ping Gong, Anke Lindner}
}

\title{\textbf{A Soft Mechanochromic Hydrogel Sensor for Space- and Time-Resolved Pressure Measurements}}

\author[a,*]{Matteo Milani}
\author[b]{Milena Lama}
\author[a]{Natan Janke}
\author[a]{Philippe Bourrianne}
\author[c]{Victoria Waltz}
\author[c]{Odile Aubrun}
\author[d]{Gustavo S. Luengo}
\author[d]{Roberto Santoprete}
\author[b]{Jian Ping Gong}
\author[a,e,*]{Anke Lindner}

\affil[a]{PMMH, ESPCI, Universit\'e PSL, CNRS, Sorbonne Universit\'e, Universit\'e Paris Cit\'e, 7 Quai Saint-Bernard, 75000 Paris, France}
\affil[b]{Faculty of Advance Life Science, Hokkaido University, Sapporo 0010021, Japan}
\affil[c]{L'Or\'eal Research and Innovation, 100 Av.\ de Stalingrad, 94550 Chevilly-Larue, France}
\affil[d]{L'Or\'eal Research and Innovation, 1 avenue Eug\`ene Schueller, 93600 Aulnay-sous-Bois, France}
\affil[e]{Institut Universitaire de France, Paris, 75005, France}
\affil[*]{Corresponding authors: \href{mailto:matteo.milani@espci.fr}{matteo.milani@espci.fr}; \href{mailto:anke.lindner@espci.fr}{anke.lindner@espci.fr}}

\date{}

\begin{document}

\twocolumn[
\begin{@twocolumnfalse}
\maketitle
\begin{abstract}
We present a deformable pressure sensor, resolved in space and time, based on a soft mechanochromic hydrogel. The sensor consists of three layers: a glass slide, the mechanochromic gel, and a PDMS membrane that encloses the gel. It has an active area of $5\times5$~cm$^2$, a pressure range of 1--8~kPa, a millimetric lateral resolution, and a temporal bandwidth of at least 100~Hz. A cross-validated calibration combining RGB imaging and hyperspectral microscopy maps the colour to the local compression of the gel and, through a mechanical calibration, to the local pressure within the gel. A simple elastic model rationalises the response of the device and provides design rules for tuning the spatial resolution and the accessible range of applied pressures through the mechanical properties of the two elastic layers. Finally, we demonstrate the versatility of the platform with four examples of possible use: shape recognition from the contact geometry, squeeze flow of a yield-stress fluid, trajectory tracking of a rotating sphere, and simultaneous mapping of contact position, contact area and normal pressure during the sliding of a human finger. These results establish the sensor as a metrological tool at the intersection of rheology, tribology and soft tactile sensing.
\end{abstract}
\vspace{1.5em}
\end{@twocolumnfalse}
]

\section{Introduction}

Soft deformable pressure sensors, with high spatial and temporal resolution, are increasingly in demand across a broad range of fields and applications~\cite{hammock2013evolution,chortos2016pursuing,yang2019electronic}.
Interactions with soft deformable surfaces are ubiquitous, both in biology and in industry~\cite{dahiya2010tactile}: touch perception through the skin~\cite{johansson2009coding,abraira2013sensory}, food manipulation and swallowing by the tongue~\cite{hiiemae1999food,chen2009food,ono2004pattern,hori2009newly}, and the pressure transmitted at the foot--ground interface during walking, where its spatial distribution is routinely used to assess gait, posture, sport performance, and injury risk~\cite{rosenbaum1997plantar,razak2012foot,burnie2023commercially,veves1992risk,willems2006prospective}.

The coupling between viscoelastic fluids and deformable elastic substrates arises in numerous everyday and industrial contexts: the spreading of a cosmetic product~\cite{krapez2020impact}, typically a viscoelastic fluid, involves squeeze and shear flow between two compliant surfaces, the finger and the skin,~\cite{burgeson2026establishing,fehlberg2025touch,derler2012tribology} yet the spatially resolved pressure distribution at this interface remains inaccessible to current tribological measurement techniques. This pressure distribution is important for sensory perception as it conditions the type of stimuli received by the skin. Similarly, in oral tribology and food rheology, the texture and mouthfeel of soft foods are governed by the coupled flow and deformation occurring between the tongue and the palate,~\cite{stokes2013oral,pradal2016oral,sarkar2019lubrication,bongaerts2007lubricating,deblais2021predicting} where compliant elastomeric substrates are increasingly used to mimic the mechanical environment of the oral cavity. More broadly, in soft matter physics, whenever a complex fluid is confined between soft substrates, the elastic deformation of the solid and the pressure field in the fluid are intimately coupled, giving rise to elastohydrodynamic phenomena that standard rigid substrate rheometry cannot capture.~\cite{snoeijer2013similarity,skotheim2004soft,skotheim2005soft,saintyves2016self,pandey2016lubrication}

Despite their relevance, existing approaches to spatially resolved pressure measurement in such systems rely on embedded rigid sensing elements~\cite{anais_new_2021,grandes_expanding_2024} that are incompatible with a deformable substrate, while the compliant pressure sensors developed for soft robotics and tactile sensing~\cite{zang_advances_2015,su2021stretchable,ruth_microengineering_2020} were designed for different mechanical boundary conditions and have not been adapted to rheological or tribological settings. Biomimetic approaches based on soft embedded sensing elements have also been explored in the context of tactile perception, but provide local rather than full-field measurements~\cite{tapie2025soft}. Existing strategies for spatially resolved pressure sensing include capacitive and piezoresistive sensor arrays,\cite{yu2023soft} optical-waveguide-based tactile sensors,\cite{kim2018graphene} and pressure-sensitive indicator films,\cite{selvadurai2015novel} but these are largely designed for rigid or semi-rigid sensing elements and discrete pixel readout rather than continuous, deformable interfaces.

Recently, among strategies compatible with a compliant, continuously deformable substrate, mechanochromic gels have emerged as a particularly promising approach, since color change is encoded directly in the elastic medium itself rather than in a separate rigid transduction layer. A recent full-field sensor based on a stretch-sensitive mechanochromic hydrogel demonstrated pressure measurements with high spatial resolution over a range of 0.2--1.5 MPa.\cite{sasso2026high} An alternative mechanochromic hydrogel, directly sensitive to compression through a pressure-dependent Bragg reflection, was recently used as a local pressure sensor in a microfluidic chip.\cite{ducloue2024color} Here, we exploit the softness and direct compression sensitivity of this gel to develop a deformable, full-field pressure sensor operating in the kPa range. 

Our device exploits the mechanochromic response of a polyacrylamide hydrogel containing thousands of stacked reflective platelet layers that produce a pressure-dependent Bragg reflection,\cite{yue2014mechano} encoding local normal stress as a spatially continuous and camera-readable color change. The device, with an active area of 5\,cm\,$\times$\,5\,cm, encodes local pressure as a continuous, spatially resolved color change in a purely elastic layer with no embedded electronics. The mechanical response of the device can be tuned independently of the sensing architecture by adjusting the encapsulating PDMS membrane. The device combines sensitivity to low pressures with millimeter-scale spatial resolution, making it particularly well suited to soft-matter and soft-contact applications involving macroscopic length scales, such as human touch. Pressure maps are acquired with a standard RGB camera, making the setup straightforward to integrate into existing rheological and tribological instruments. The versatility of this approach is demonstrated through rigid object detection, trajectory tracking, squeeze flow characterization, and pressure mapping during finger sliding, directly addressing the challenge of simultaneously resolving contact location and intensity on a soft, deformable interface.

\section{Materials and Methods}

\subsection{Working principle}

\begin{figure}[htbp]
\centering
\includegraphics[width=\columnwidth]{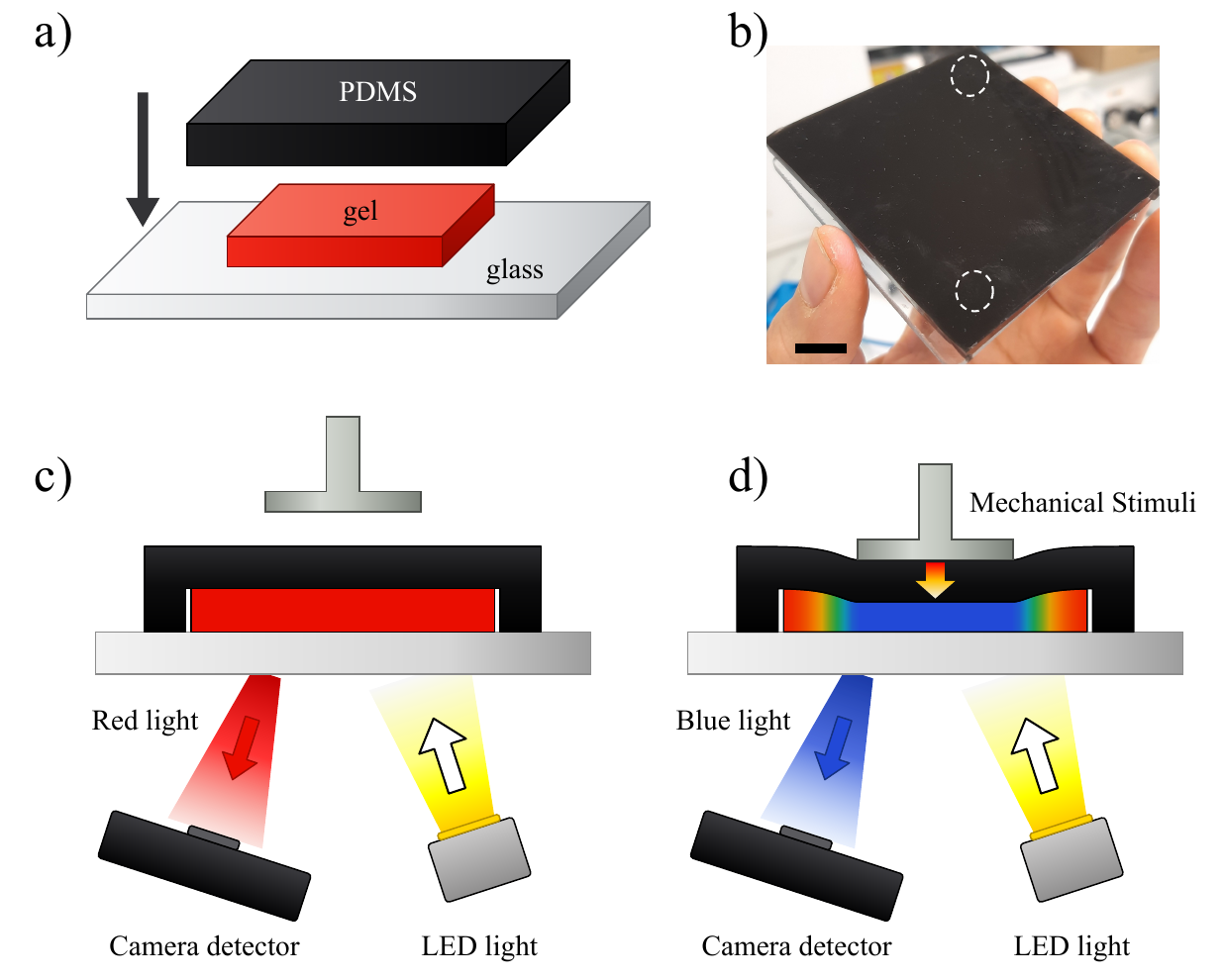}
\caption{\textbf{Device:} \textbf{(a)} Schematic of the device showing its three main components: glass, the gel, and the black PDMS. \textbf{(b)} Photograph of the device. The white dashed circles indicate the location of the holes used to flush the solvent. Scale bar: 1\,cm. \textbf{(c)} Sketch of the pressure sensor and underneath illumination in absence of external stimuli, and under compression \textbf{(d)}.}
\label{fig:device}
\end{figure}

The pressure sensor is shown in Fig.~\ref{fig:device}. It is composed of three elements: a PDMS membrane, the color-changing hydrogel, and a glass slide. The hydrogel layer has lateral dimensions of $5 \times 5$~cm$^2$ 
and a thickness of $1.3 \pm 0.1$~mm, while the PDMS membrane 
is 1.5~mm thick. With this device, stress is applied from the top, while the resulting color change is observed from the bottom, see Fig.~\ref{fig:device}c. The mechanical response of the system is governed by the mechanical coupling between the PDMS membrane and the mechanochromic gel. When a mechanical stimulus is applied the PDMS membrane deforms, transmitting the pressure to the mechanochromic gel below, which changes color according to the local compression, as sketched in Fig.~\ref{fig:device}d. The fabrication steps of each component, together with their characterization and their effects on the mechanical coupling, are detailed in the following subsection, while the detail of the mechanical response will be given in Sec.~\ref{sec:Sensopr mechanics}.

\subsection{Soft PDGI/PAAm Hydrogel Synthesis and Characterization}\label{sec:gel properties alone}

PDGI/PAAm lamellar hydrogels were synthesized by simultaneous free-radical polymerization of dodecyl glyceryl itaconate (DGI) and acrylamide (AAm), following a procedure adapted from that previously reported elsewhere~\cite{haque2010unidirectional}. The precursor solution contained 0.10\,M DGI, 2.0\,M AAm, 2.5\,mM N,N$'$-methylenebis(acrylamide) (MBAA) as a crosslinker, 0.030\,mM sodium dodecyl sulfate (SDS), and 2.0\,mM Irgacure as a photoinitiator. The vial was left for $\sim$10\,hours in a water bath at 55\,$^{\circ}$C in order to induce the formation of self-assembled DGI bilayers. The precursor solution was then introduced into a reaction chamber composed of two parallel glass plates separated by a 0.5\,mm silicone spacer. Shear flow generated during injection into the chamber induced macroscopic uniaxial alignment of the self-assembled DGI lamellar bilayers parallel to the glass surfaces. Immediately after filling, the precursor solution was polymerized under an argon atmosphere by UV irradiation (365\,nm) at $\sim$40\,$^{\circ}$C for 11\,h, thereby homopolymerizing the aligned DGI bilayers within the chemically crosslinked PAAm matrix. After polymerization, the gels were removed from the reaction chamber and immersed in a large excess of ultrapure water for at least 1\,week to reach equilibrium swelling. In order to produce soft hydrogels, we used a procedure adapted from that previously reported elsewhere~\cite{yue2014mechano,ducloue2024color}. The PAAm network of the PDGI/PAAm hydrogels was partially hydrolyzed by immersing the gels in 1\,M KOH aqueous solution at 50\,$^{\circ}$C for different durations, up to 90\,min. During hydrolysis, the partial conversion of PAAm amide groups to carboxyl groups drives gel swelling. Following hydrolysis, the gels were stored until further use in a 1~M potassium phosphate buffer (KH$_2$PO$_4$/K$_2$HPO$_4$, pH~6.9). This structural expansion causes the rigid PDGI bilayers to fracture into small, discontinuous domains while retaining their local lamellar ordering. Consequently, the overall mechanical response is dominated by the soft, continuous PAAm matrix, while the embedded lamellar domains selectively diffract light. This fabrication protocol allows us to produce hydrogel sheets  with lateral dimensions of $7 \times 7$~cm$^2$. The thickness  of the fully swollen hydrolyzed gel is $1.3 \pm 0.1$~mm.

The Young's modulus of the hydrogels was determined by spherical indentation using a universal testing machine (Tensilon, RTG-1310, Orientec Co.). Sheet-shaped gel samples were placed on a glass plate supported by a rigid metal plate. Indentation was performed using a spherical probe of radius $r=$1\,mm at an indentation rate of 0.5\,mm/min. For each gel sample, measurements were performed at a minimum of three different locations to account for spatial variations in mechanical properties. The Young's modulus, $E$, was determined from the relationship between the indentation force $F$ and indentation depth $\delta$ using the Hertz contact model~\cite{mckee2011indentation}:
\begin{equation}
    F = E\,\frac{4 r^{1/2}}{3\left(1 - \nu^2\right)}\, \delta^{3/2}
    \label{eq:indentation}
\end{equation}

The maximum indentation depth was 0.05 mm, and the Poisson ratio of the hydrogel was assumed to be $\nu = 0.5$. These measurements yielded a Young’s modulus of approximately \,5 kPa for the hydrolyzed gel prior to its integration into the device, with some sample-to-sample variation arising from differences in synthesis and hydrolysis. 

\subsection{PDMS Membrane}

To fabricate a black PDMS cage, carbon-black pigment (Silc Pig 80533) is first dispersed into the uncrosslinked RTV PDMS base at a concentration of 1\,wt\% using a mechanical stirrer: SpeedMixer DAC 150.1 FVZ. The crosslinker is then added at a weight ratio of 10\,wt\% relative to the PDMS--pigment mixture. The composite is poured into a square mold that defines the outer frame of the sensor ($6.5 \times 6.5$~cm$^2$), and residual air bubbles are removed by placing the mold under vacuum for at least 5\,h. The mold is subsequently cured in a convection oven at 60\,$^\circ$C for 24\,h. After crosslinking, the PDMS frame is demolded and two through-holes of 1\,mm diameter are punched, which serve as inlet and outlet ports for flushing buffer solution into the device to maintain hydrogel hydration during storage and experiments (see Fig.~\ref{fig:device}b). This protocol yields a PDMS membrane with Young modulus of $1.3\pm0.1$~MPa~\cite{schneider2009process} and thickness $1.5$~mm. 

\subsection{Device Assembly}

As shown in Fig.\,\ref{fig:device}a, the sensor is assembled by enclosing the hydrogel within the PDMS frame and bonding the frame to a glass substrate by plasma bonding. Two points require particular attention during this step. First, the glass slide must be free of any surface treatment that would inhibit bonding. Second, the hydrogel surface must be lightly dried prior to plasma activation, as excess solvent prevents adhesion between the PDMS and the glass. After bonding, the assembly is left to rest for 30\,min, after which fresh buffer solution is flushed through the inlet port until the gel recovers its characteristic red color, confirming full rehydration. To avoid leakages during experiments, two small PDMS plugs, fabricated at a crosslinker ratio of 1:40\,w/w, are used to seal the inlet and outlet ports, preventing solvent from escaping during loading.

\subsection{Experimental Setup}

Most of the data presented in this work are acquired using a Nikon D5200 camera. The spectral response of the individual color channels can introduce nonlinearities in the relation between hue values and deformation, particularly across the blue--green range.\cite{sasso2026high} We therefore validate the RGB response of the camera against hyperspectral measurements. Raw images are acquired in RGB format and subsequently converted to the HSV color space, following the approach of Ducloue et al.~\cite{ducloue2024color}; the hue channel (H) is retained as the primary observable. For the color calibration procedure described in Sec.~\ref{sec:Colorcalib}, a hyperspectral camera, HSI IMEC snapscan VNIR, is used to obtain spectrally resolved reflectance maps of the hydrogel surface.

Mechanical stress can be applied to the sensor through a variety of approaches. In this work, we demonstrate automated actuation using a rheometer, allowing controlled indentation with prescribed speed and depth, as well as rotational motion with simultaneous torque measurements. Direct manual application is also employed for the finger-sliding experiments.

Automated experiments are performed using an Anton Paar MCR 501 rheometer equipped with an optical access configuration that allows imaging of the sensor from below. A custom bottom plate with a window matching the active area of the pressure sensor is used in place of the standard plate. The hydrogel is illuminated from below by a collimated Ring LED source from Thorlabs and the reflected image is redirected toward the camera by a flat mirror placed beneath the rheometer stage, as shown schematically in Fig.~\ref{fig:device}c,d. 

The rheometer upper fixture consists of an Anton Paar shaft adapter fitted with standard parallel plates, to which interchangeable indenters of varying geometry are attached. For experiments involving circular motion, the indenter is mounted off-axis on the plate, such that rotation of the rheometer generates a circular trajectory over the sensor surface. Indenters are fabricated either from stainless steel or by stereolithography 3D printing (Form 3, Formlabs), allowing systematic variation of contact geometry across experiments.

\subsection{Color Calibration}\label{sec:Colorcalib}

The compression of the mechanochromic gel is directly related to the wavelength $\lambda$ of the reflected light through the change in spacing between the reflective layers. The relation between the hue value $H$ obtained from the RGB images and the wavelength $\lambda$ might however depend on the camera response and therefore requires calibration before the gel strain can be determined. 

\begin{figure}[htbp]
\centering
\includegraphics[width=\columnwidth]{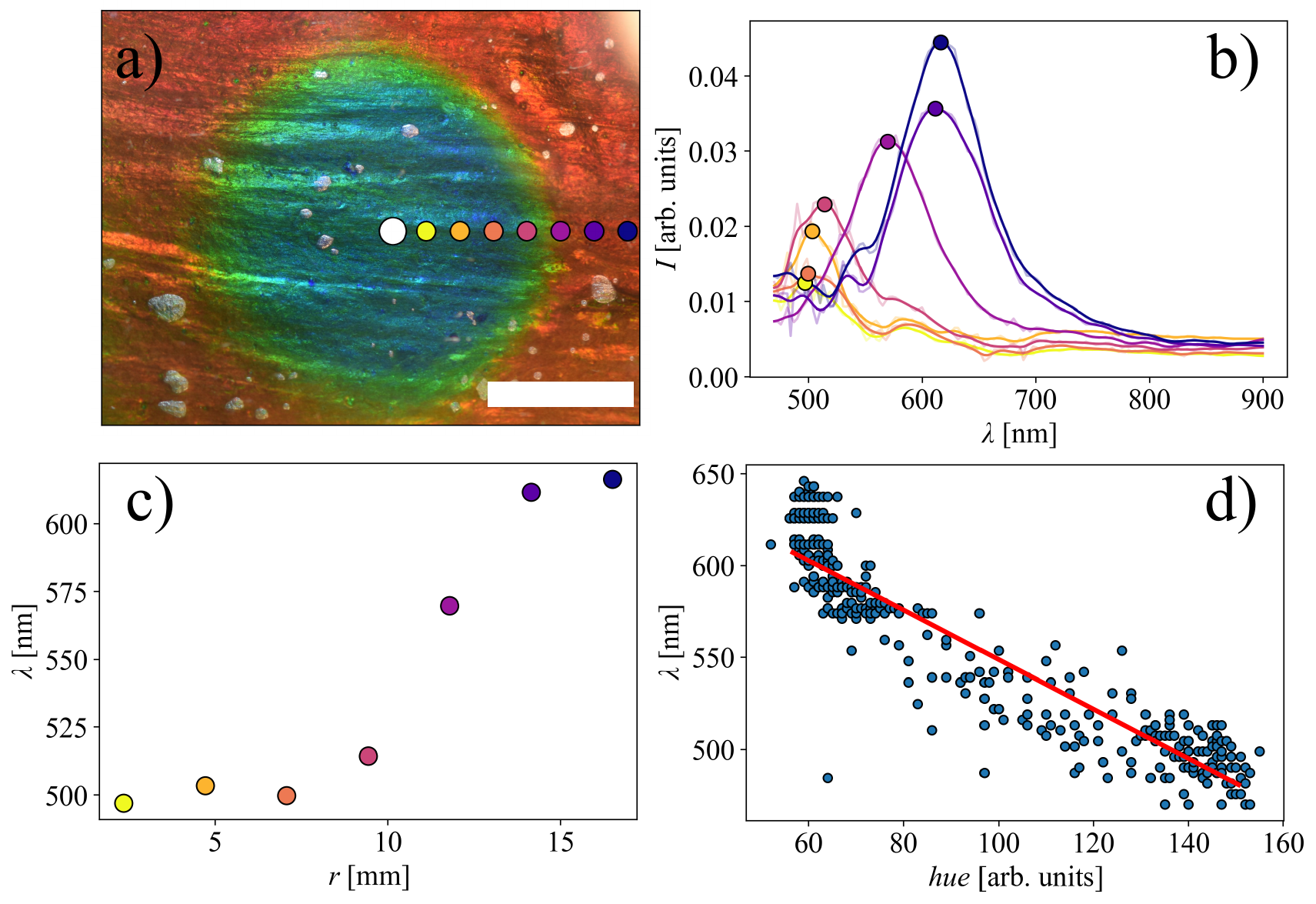}
\caption{\textbf{Color calibration:} \textbf{(a)} RGB image of the device compressed by a cylinder, acquired from the same position as the spectral camera. The colored circles indicate the locations from which the spectra shown in panels b and c were extracted using the hyperspectral camera. \textbf{(b)} Spectral intensity $I$ as a function of wavelength $\lambda$; each color corresponds to a different region of the device.  \textbf{(c)} Wavelength corresponding to the maximum of the spectra as a function of the radius $r$. \textbf{(d)} Hue--wavelength calibration curve $\lambda(hue)$ obtained by measuring the hue value from the RGB image and $\lambda$ from the spectral camera over a grid of 800 points spanning the entire image. The red solid line is a linear fit to the data ($R^2 = 0.92$)}
\label{fig:spect_cam}
\end{figure}

The hue-to-wavelength calibration is performed in two steps. First, a white balance correction is applied to the RGB images. Then, simultaneous images of the sensor are acquired with both the Nikon camera and the hyperspectral camera under identical illumination and geometry, as shown in Fig.~\ref{fig:spect_cam}. For each of a grid of 800 locations spanning the full sensor area, the local spectrum is extracted from a $100\,\text{px}^2$ region of the hyperspectral image (see Fig.~\ref{fig:spect_cam}b for an example of 8 spectra taken from selected points): the wavelength $\lambda$ at the spectral peak identifies the Bragg condition and thus the local layer spacing. The corresponding hue value is read from the co-registered Nikon image. Linear fitting ($R^2 = 0.92$) of the 800 point pairs yields the hue--$\lambda$ calibration curve shown in Fig.~\ref{fig:spect_cam}d. Hue values below 60 are considered saturated and excluded from quantitative analysis. This calibration curve is consistent with the one obtained in previous work~\cite{ducloue2024color}.

\subsection{Strain of the mechanochromic gel}
The strain field $\varepsilon$ in the vertical direction is obtained from the measured wavelength $\lambda_d$: 

\begin{equation}
    \epsilon=(\lambda_0 - \lambda)/\lambda_0
\end{equation}
where $\lambda_0 \approx 630$\,nm is the Bragg wavelength of the undeformed, fully swollen gel. The total compressive displacement of the gel column $w$ is then obtained as:
\begin{equation}
    w = h\varepsilon=N\,(\lambda_0 - \lambda),
\end{equation}
with $N = h/\lambda_0$ being the number of reflective layers, estimated from the gel thickness $h = \text{1.3} \pm \text{0.1}$\,mm, giving $N \approx 2000$, consistent with the fabrication specifications. The optical response of the gel limits the range of measurable compressive displacements to $50~\mu \mathrm{m}\leq w_M\leq300~\mu \mathrm{m}$, with the lower limit set by the sensitivity of the colour measurement and the upper limit by the saturation of the optical response. 

\section{Sensor Mechanics}\label{sec:Sensopr mechanics}

\begin{figure}[htbp]
  \centering
  \includegraphics[width=\columnwidth]{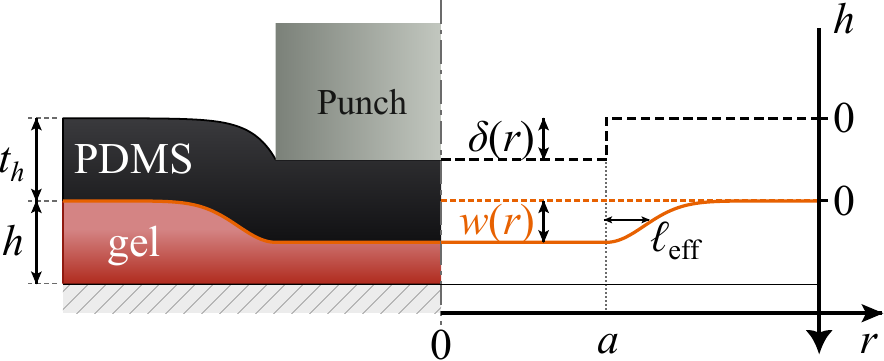}
\caption{Sketch of the pressure sensor indented by a flat punch of radius $a$ to a depth $\delta$. The system is modelled as a bilayer of laterally infinite extent: a PDMS membrane of thickness $t_h$ on a gel layer of thickness $h_\mathrm{gel}$. The indentation creates a deflection profile $w(r)$ at the top of the gel, which decays over a characteristic length $\ell_{\mathrm{eff}}$.
}
  \label{fig:sketch}
\end{figure}

\subsection{Mechanical model}

To understand the mechanical response of the pressure sensor, we consider indentation by a flat punch of radius $a$ to a depth $\delta$. Its mechanical response can be rationalized by modeling the system as two elastic components, the PDMS membrane and the gel as sketched in Fig.~\ref{fig:sketch}. Outside the punch ($r>a$), the response results from the competition between the bending of the PDMS layer and the compression of the gel. We first describe the PDMS membrane within the framework of thin-plate theory. For a small deflection $w_0$ extending over a lateral distance $\ell$, the bending energy of the membrane then scales as $U_b\sim D\,\big(\frac{w_0}{\ell^{2}}\big)^{2}\ell^{2}$, and the compression energy of the gel as $U_c\sim k\,w_0^{2}\,\ell^{2}$, whith $D=E_\mathrm{PDMS}\,t_h^{3}/[12\,(1-\nu_\mathrm{PDMS}^{2})]$ is the bending stiffness of the membrane and $k=E_\mathrm{eff}/h$ is the compressive stiffness of the mechanochromic gel, with \(E_\mathrm{eff}\) the effective compressive modulus of the gel in the confined sensor geometry. Bending induces a spread of the deformation, whereas compression localizes it. Balancing both elastic energies defines a characteristic length:
\begin{equation}
    \ell\sim\left(\frac{D}{k}\right)^{1/4}=\left(\frac{E_\mathrm{PDMS}\,t_h^{3}\,h}{12\,(1-\nu_\mathrm{PDMS}^{2})\,E_\mathrm{eff}}\right)^{1/4},
    \label{eq:ell}
\end{equation}
The thin-plate approximation is expected to be valid when the membrane thickness is small compared with the characteristic length of the deformation, i.e. \(t_h<\ell\).

Under the punch ($r<a$), we extend the model by allowing for compression of the membrane through its thickness. Its top surface is displaced by $\delta$ and its bottom surface, which coincides with the top of the gel, by $w$, so that $\delta-w$ is the local reduction in membrane thickness. We model this compression as a local linear elastic response, with the compressive stiffness of the membrane approximated by $k_l=E_\mathrm{PDMS}/t_h$. The associated elastic energy scales as $U_l\sim k_l(\delta-w_0)^2\ell^2$. In this region, bending therefore competes with the compression of both the gel and the membrane, introducing a second characteristic length,
\begin{equation}
    \xi\sim\left(\frac{D}{k+k_l}\right)^{1/4}\simeq\frac{t_h}{\left[12\,(1-\nu_\mathrm{PDMS}^{2})\right]^{1/4}},
    \label{eq:xi}
\end{equation}
where we have used the approximation \(k_l\gg k\). In this limit, the characteristic length \(\xi\) depends only on the thickness and Poisson ratio of the membrane and is independent of the elastic moduli of both the membrane and the gel. 
We could then alter the equation for the deflection profile by considering a local indentation $\delta$ in the central area $(r<a)$~\cite{timoshenko1959theory}:
\begin{equation}
    D\,\nabla^{4} w + k\,w =
    \begin{cases}
        k_l\,(\delta-w), & r< a,\\[2pt]
        0, & r\ge a.
    \end{cases}
    \label{eq:mechanic response}
\end{equation}
The left-hand side accounts for the bending of the membrane and the compression of the gel~\cite{timoshenko1959theory}, and the right-hand side for the compression of the membrane under the punch. For $a\gg\ell$ and $a\gg\xi$, we can neglect the curvature of the punch circumference and reduce the problem to a one-dimensional description in the direction perpendicular to the edge~\cite{hetenyi1946beams}. In this limit, Eq.~\eqref{eq:mechanic response} has the following analytical solution:
\begin{equation}
    \frac{w}{\delta}=
    \begin{cases}
        \alpha\left[1-(1-\gamma)\,e^{-v}\left(\cos v-\beta\sin v\right)\right], & r< a,\\[6pt]
        \alpha\,\gamma\,e^{-u}\left(\cos u+\beta\sin u\right), & r\ge a,
    \end{cases}
    \label{eq:profile_edge}
\end{equation}
where $u=(r-a)/(\sqrt{2}\,\ell)$ and $v=(a-r)/(\sqrt{2}\,\xi)$ are the dimensionless distances from the punch edge, and the coefficients $\alpha$, $\beta$ and $\gamma$ are expressed in terms of the stiffness $k_l$, $k$ and the two characteristic lengths $\ell$ and $\xi$ (see SI). 

Our elastic model also rationalises the force response of the device. Since the characteristic length \(\ell\) is much smaller than the distance between the punch edge and the supporting frame, the membrane deformation vanishes far from the punch, and the bending term in Eq.~\eqref{eq:mechanic response} vanishes upon integration over the entire surface. The normal force exerted by the punch is therefore given by the total elastic reaction of the gel:
\begin{equation}
  F_n=\int k\,w\,\mathrm{d}A=2\pi k\int_0^{a}w(r)\,r\,\mathrm{d}r+2\pi k\int_a^{\infty}w(r)\,r\,\mathrm{d}r .
  \label{eq:force_int}
\end{equation}
With the profile of Eq.~\eqref{eq:profile_edge}, both integrals can be evaluated analytically. Interestingly, the two characteristic lengths \(\ell\) and \(\xi\) enter the resulting expression through their difference, which defines an effective length \(\ell_\mathrm{eff}=\ell-\xi\). The normal force is then given by
{\small
\begin{equation}
  F_n=\pi k\,\delta\,\Big(\underbrace{a^{2}}_{\text{comp.}}+\underbrace{2\sqrt{2}\,a\,\ell_\mathrm{eff}+2\,\ell_\mathrm{eff}^{2}}_{\text{bend.}}\Big)
     =\pi k\,\delta\left(a+\sqrt{2}\,\ell_\mathrm{eff}\right)^{2}
  \label{eq:force}
\end{equation}}%
where we have again used the approximation \(k_l\gg k\), yielding \(\alpha\simeq1\).
Eq.~\eqref{eq:force} clarifies the respective roles of the gel and of the PDMS membrane: the gel sets the force range through its stiffness $k$, and the membrane extends it by spreading the load over a larger area. The resulting normal force is equivalent to that obtained by compressing the gel uniformly over a circular area of effective radius \(a_\mathrm{eff}=a+\sqrt{2}\,\ell_\mathrm{eff}\). Allowing for compression of the membrane through its thickness 
reduces the lateral spreading of the load, decreasing the effective radius from $a+\sqrt{2}\,\ell$ to $a+\sqrt{2}\,(\ell-\xi)$.

\subsection{Model parameters and validation}

\begin{figure}[htbp]
  \centering
  \includegraphics[width=0.8\columnwidth]{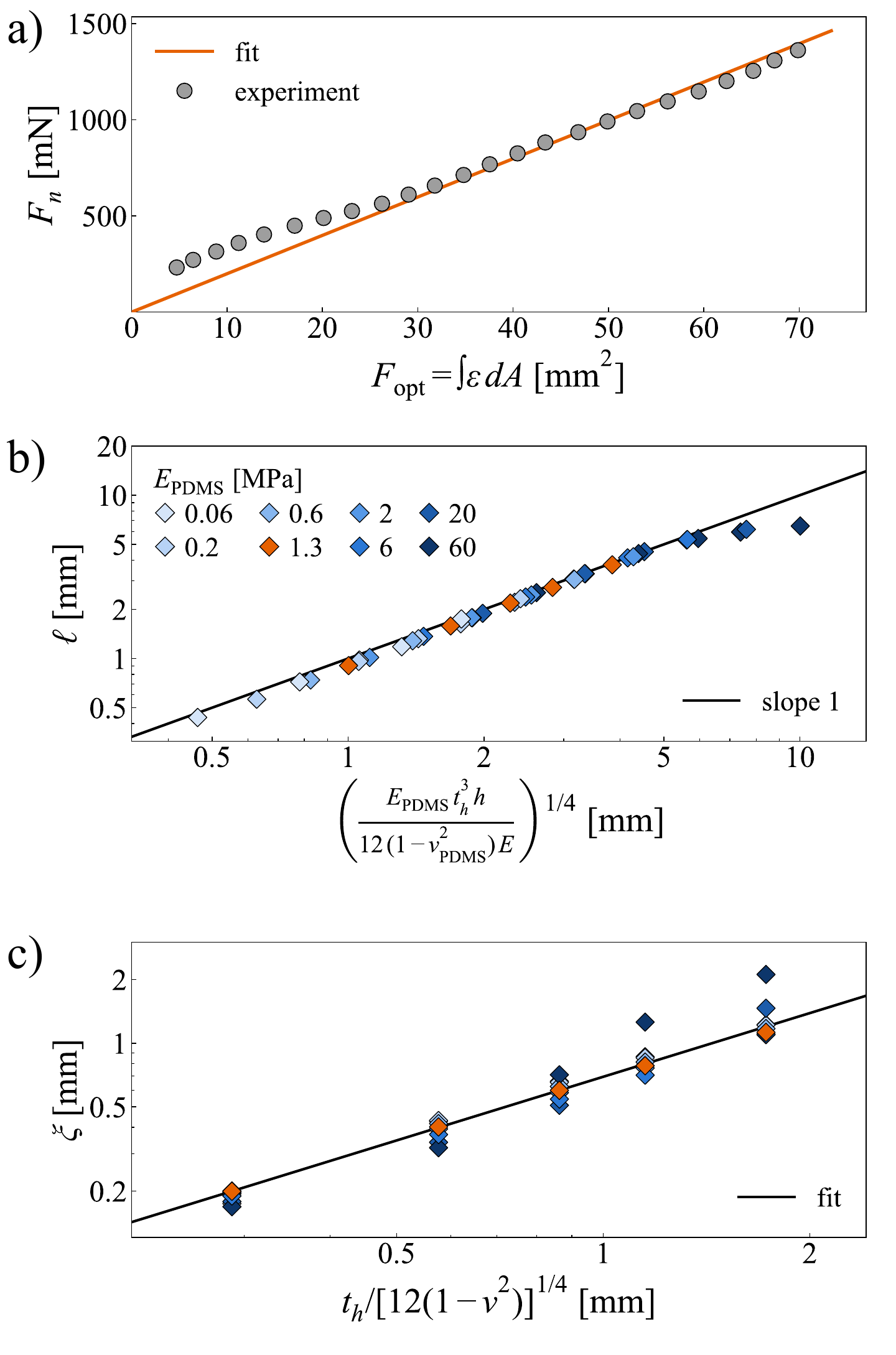}
    \caption{\textbf{Determination of model parameters} (a) Normal force measured by the rheometer as a function of the strain integrated over the gel, $\int \varepsilon\,\mathrm{d}A$, during loading; the slope gives the effective modulus of the gel, $E_\mathrm{eff}=19.9$~kPa. (b) Characteristic length $\ell$ as a function of $\left(\frac{E_\mathrm{PDMS}\,t_h^{3}\,h}{12\,(1-\nu_\mathrm{PDMS}^{2})\,E}\right)^{1/4}$; the data collapse on Eq.~\ref{eq:ell}. (c) Compression length $\xi$ as a function of $t_h/[12\,(1-\nu_\mathrm{PDMS}^{2})]^{1/4}$; the data are in a correct agreement with the scaling of EQ.~\ref{eq:xi} witha prefactor $\eta=0.69\sim 1$. In (b) and (c), the data are extracted from FEM simulations, and colors correspond to different PDMS moduli.}
  \label{fig:adjustable params}
\end{figure}

In Sec.~\ref{sec:gel properties alone}, the mechanical properties of the gel were measured prior to its integration into the device. Once integrated, additional effects, such as friction at the interfaces, may modify its mechanical response. We therefore measure the effective compressive modulus in situ: we indent the sensor with a rheometer, which records the normal force $F_n$, while the local strain \(\varepsilon\) of the gel is deduced from the images simultaneously recorded by the camera. An important consequence of our mechanical model is that the normal force can be directly related to the strain field in the gel, independently of the mechanical properties of the membrane. Using $F_n=E_\mathrm{eff}\int_A\varepsilon\,\mathrm{d}A$, we plot $F_n$ as a function of $\int_A\varepsilon\,\mathrm{d}A$ and obtain a straight line (Fig.~\ref{fig:adjustable params}a), whose slope gives $E_\mathrm{eff}=19.9$~kPa. This value is same order of magnitude yet larger than the Young's modulus of the gel alone, $E\simeq5$~kPa, which we attribute to the membrane restricting the lateral expansion of the gel and additionally to the friction at the interfaces with the glass slide.

Once the effective compressive modulus of the gel has been determined in situ, the optically measured strain field can be directly converted into a spatially resolved quantitative pressure field in the gel, \(P_\mathrm{gel}(x,y)=E_\mathrm{eff}\,\varepsilon(x,y)\). This approach can also be used for other loading geometries, provided that the effective compressive modulus is not significantly modified by changes in the local confinement of the gel.

We then test the scaling laws for $\ell$ and $\xi$ with FEM simulations in which the thickness and the moduli of both the membrane and of the gel are varied, measuring $\ell$ and $\xi$ for each run, extract from the shape profile of the simulations.
Remarkably, $\ell$ follows the predicted scaling, Eq.~\eqref{eq:ell}, with any adjustable parameter (Fig.~\ref{fig:adjustable params}b). Similarly, $\xi$ follows the predicted scaling $\xi=\eta t_h/[12\,(1-\nu_\mathrm{PDMS}^{2})]^{1/4}$, with a prefactor of the order of the unit $\eta=0.69$ (Fig.~\ref{fig:adjustable params}c). The parameter $\eta$ enters the model only through $\xi$ and likely reflects the limitations of thin-plate theory at length scales comparable to the membrane thickness, where three-dimensional effects, such as non-uniform compression and transverse shear, become important. Using this corrected expression for \(\xi\),  we obtain an effective length of $\ell_\mathrm{eff}=1.77$~mm for our device.

\begin{figure}[htbp]
  \centering
  \includegraphics[width=\columnwidth]{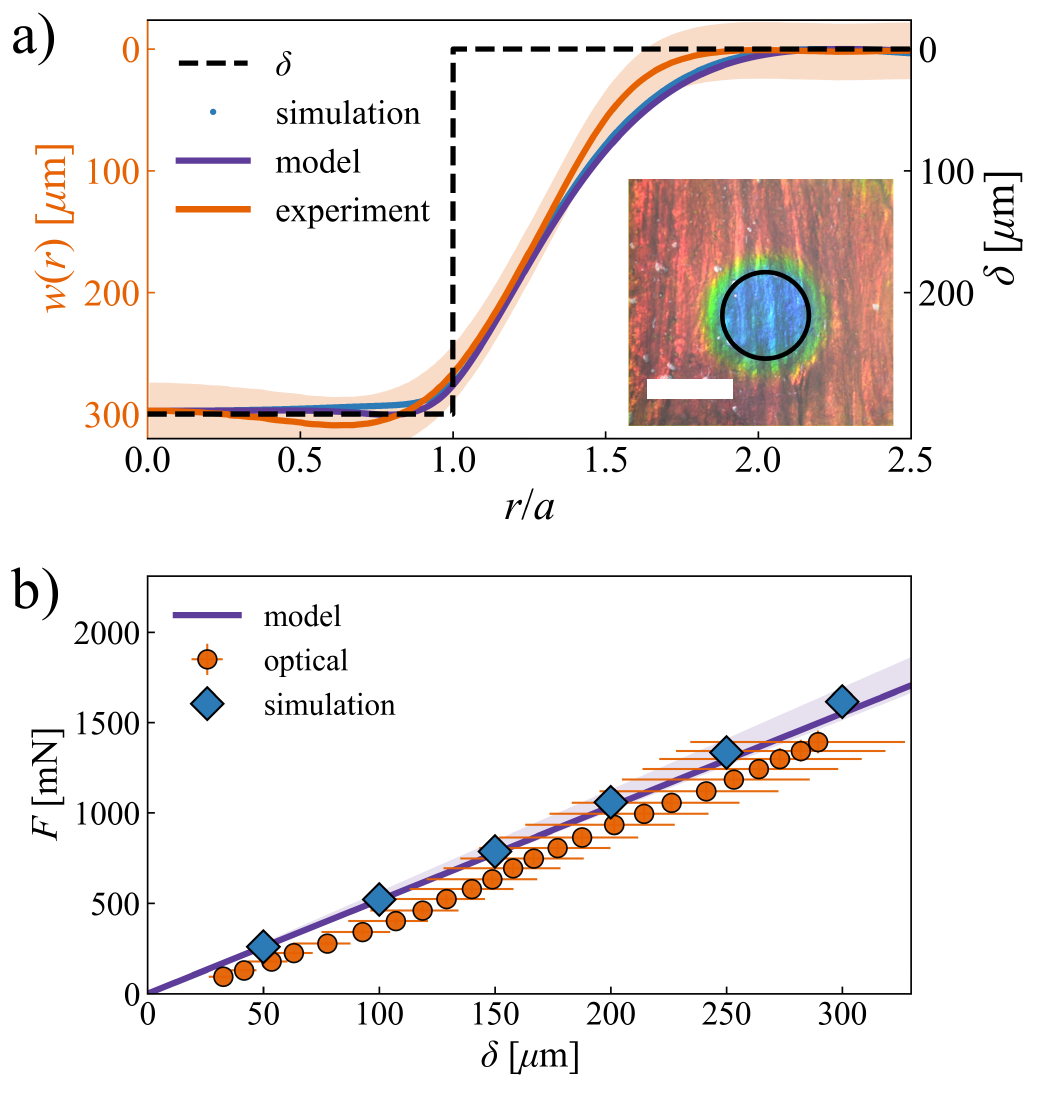}
  \caption{\textbf{Model validation} (a) Indentation profiles for an imposed indentation $\delta=300~\mu$m. Indenter (black dashed line), analytical model (purple), simulated gel top (blue) and experiment (orange). (b) Force versus indentation: elastic model (purple line), simulation (blue diamonds), optical force $F_\mathrm{opt}=E_\mathrm{eff}\int_A\varepsilon\,\mathrm{d}A$ (orange circles). }
  \label{fig:model validation}
\end{figure}

Finally, we compare the analytical profile, Eq.~\eqref{eq:profile_edge}, with the numerical and experimental profiles. The simulations are performed with the parameters of our device $E_\mathrm{PDMS}=1.3$~MPa, $t_h=1.5$~mm, $E=5$~kPa and $h_\mathrm{gel}=1.3$~mm, and a punch radius of \(a=7.5\)~mm. The analytical profile, obtained without any further adjustable parameters, agrees very well with both the numerical and experimental results when using the effective modulus $E_{\mathrm{eff}}=19.9$kPa (Fig.~\ref{fig:model validation}a). The same holds for the force: the indentation stiffness predicted by Eq.~\eqref{eq:force}, $F_n/\delta\simeq4.8$~N/mm, agrees with the simulations and the force reconstructed from the experimentally measured strain field (Fig.~\ref{fig:model validation}b), confirming the validity of the model.

\section{Sensor Properties and Tunability }

\subsection{Spatial resolution}

\begin{figure}[htbp]
  \centering
  \includegraphics[width=\columnwidth]{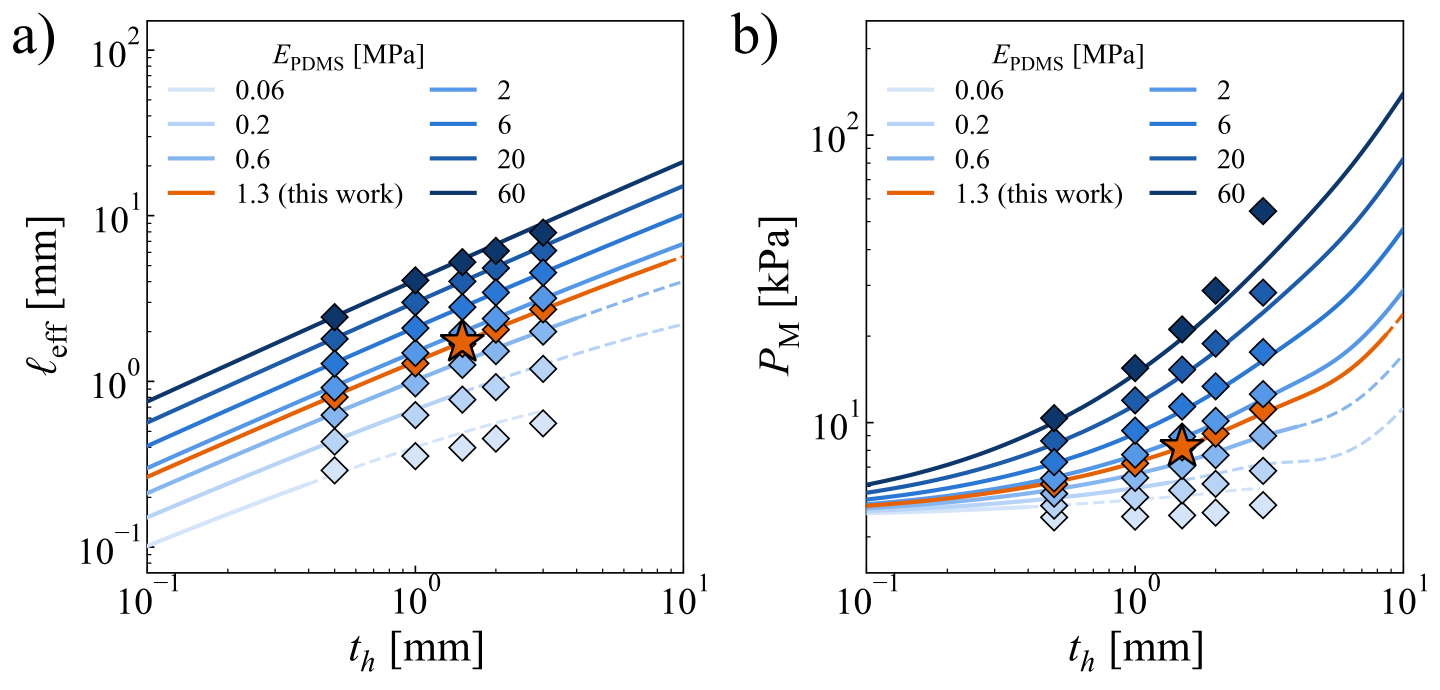}
    \caption{\textbf{Sensor tunability.} (a) Characteristic length $\ell_{\mathrm{eff}}=\ell-\xi$ and (b) maximum pressure $P_\mathrm{M}$ as a function of the membrane thickness $t_h$, for different membrane moduli $E_\mathrm{PDMS}$ (colours). The gel properties are fixed to those of our device, with \(E=5\) kPa and \(h_\mathrm{gel}=1.3\) mm. Solid lines show the model predictions for \(t_h<\ell\), while dashed lines show its extrapolation to \(t_h>\ell\). The diamonds correspond to FEM simulations, with the orange diamond corresponding to the parameters of our device.}
  \label{fig:tunability}
\end{figure}

As shown in the previous section, the lateral length scale $\ell_{\mathrm{eff}}=\ell-\xi$ characterizes the lateral spreading of the applied load and thus provides a measure of the spatial resolution of the device. For our gel, $\ell_{\mathrm{eff}}$ increases monotonically with the membrane thickness $t_h$ and with the stiffness ratio, through $E_\mathrm{PDMS}/E_\mathrm{eff}$ in the regime \(t_h<\ell\) (solid lines in Fig.~\ref{fig:tunability}a). The dashed lines show the extrapolation of the model to \(t_h>\ell\). These trends are also captured by the FEM simulations. The spatial resolution can therefore be tuned by varying the membrane thickness and stiffness, with finer spatial resolution achieved using thinner and softer membranes. For our device, the measured effective length is \(\ell_\mathrm{eff}=1.77\) mm (orange symbol in Fig.~\ref{fig:tunability}a).

\subsection{Pressure range}

\begin{figure}[htbp]
\centering
\includegraphics[width=0.9\columnwidth]{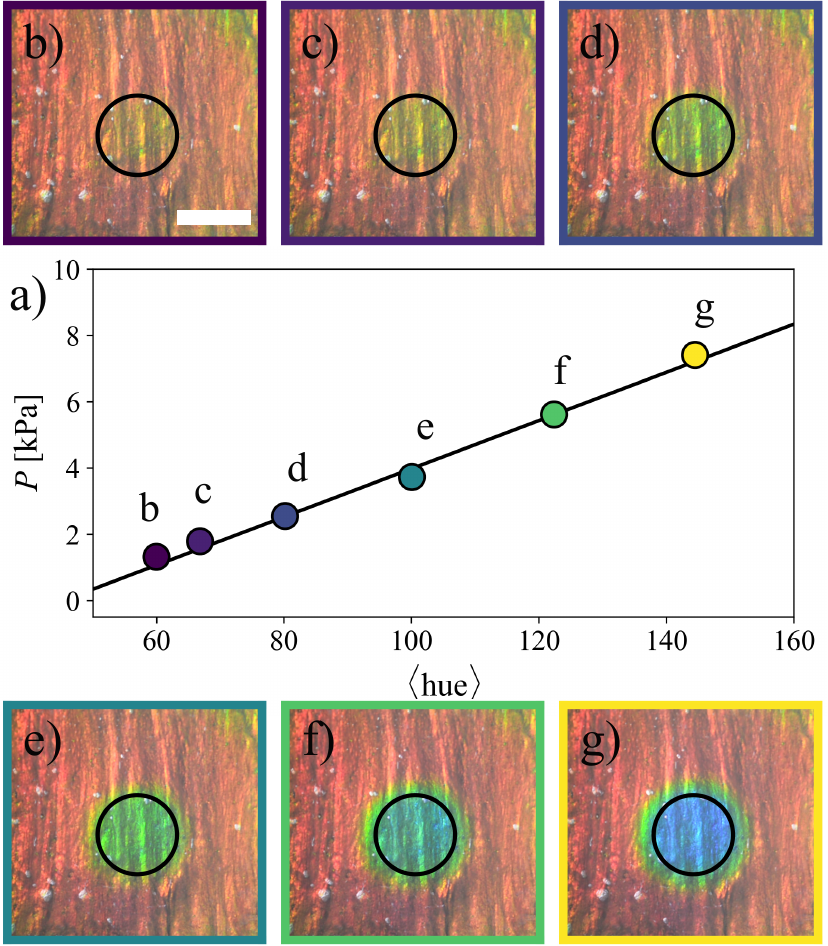}
\caption{\textbf{Pressure calibration.} \textbf{(a)} Pressure carried by the gel under the indenter, $P=\phi\,F_n/A_0$, versus the hue averaged over the same area; the black line is a linear fit ($R^2=0.995$). The coloured circles correspond to the images in panels \textbf{(b)--(g)}, whose frame colours match the symbols; the black circle marks the disk of diameter 1.5~cm over which the hue is averaged.}
\label{fig:pressure_calibration}
\end{figure}

As for the spatial resolution, the model allows us to predict the pressure range of the device. The maximum measurable pressure, i.e.\ the mean pressure under the punch when the colour saturates, is obtained from Eq.~\eqref{eq:force} as

\begin{equation}
    P_{\mathrm{M}}=P_{\mathrm{M,gel}}\left(1+\frac{\sqrt{2}\,\ell_{\mathrm{eff}}}{a}\right)^{2},
    \label{eq:Pmax}
\end{equation}
where $P_{\mathrm{M,gel}}=E_{\mathrm{eff}}\,w_{M}/h_\mathrm{gel}\approx4.6$~kPa is the maximum pressure measurable by the gel alone, and $w_{M}\approx300~\mu$m is the maximum detectable compressive displacement of the gel. By redistributing the applied load over a larger area of the gel, the membrane allows a higher pressure to be applied before the optical response of the gel saturates. The membrane thus extends the range of the gel by the factor $(1+\sqrt{2}\,\ell_{\mathrm{eff}}/a)^{2}$: under the punch, the gel carries only the fraction $\phi=(1+\sqrt{2}\,\ell_{\mathrm{eff}}/a)^{-2}$ of the load, the rest being transmitted by the membrane to the gel outside the contact. Within the validity of the our model, $P_{\mathrm{M}}$ increases monotonically with the membrane thickness $t_h$ and with its modulus $E_\mathrm{PDMS}$ (Fig.~\ref{fig:tunability}b). For our device ($a=7.5$~mm, $\ell_{\mathrm{eff}}=1.77$~mm), $P_{\mathrm{M}}\approx1.78\,P_\mathrm{M,gel}\approx8.2$~kPa. 
The minimum measurable pressure follows from the minimum detectable compressive gel displacement $w_{m}\approx50~\mu$m. Since both pressure limits are related to the corresponding gel displacements through the same proportionality factor, $P_{\mathrm{min}}=(\delta_{m}/\delta_{M})\,P_{\mathrm{M}}\approx1.4$~kPa. The dynamic range $P_\mathrm{M}/P_\mathrm{min}=\delta_M/\delta_m\approx6$ is therefore fixed by the optical response of the gel and is independent of the the mechanical properties of both the membrane and the gel.

The membrane properties thus allow the accessible pressure range and spatial resolution of the sensor to be tuned. Thicker and stiffer membranes shift the accessible pressure range towards higher pressures at the expense of spatial resolution, while leaving the dynamic range unchanged.

\subsection{Pressure calibration}

For practical applications, it may be convenient to establish a direct relationship between the measured colour and the applied pressure, without relying on a mechanical model of the sensor response or on a determination of the effective compressive modulus of the gel. To illustrate this approach, we revisit the indentation experiments presented above and plot the mean hue $\langle\text{hue}\rangle$ over the cross-sectional area of the indenter, $A_0=\pi a^2$, as a function of the applied pressure $P=F_n/A_0$.

The two quantities are linearly related over the range of pressures investigated (Fig.~\ref{fig:pressure_calibration}a), with a slope of $0.073\pm 0.001$~kPa per hue unit ($R^2=0.995$). As the applied pressure increases, the region under the indenter turns from red to green  and blue (Fig.~\ref{fig:pressure_calibration}b--g). The colour of the  unloaded gel corresponds to $P\approx 0.4$~kPa on the linear fit,  and the mean hue under the indenter exceeds its unloaded value by  two standard deviations at $P\approx 0.9$~kPa, which sets the lower  detection limit. The calibration extends up to $7.8$~kPa, the highest  applied pressure reached in the experiment. These experimentally  determined pressure limits are consistent with the accessible pressure  range predicted in Section~4.2, from $P_\mathrm{min}\approx1.4$~kPa  to $P_\mathrm{M}\approx8.2$~kPa.

Although the resulting calibration depends on the contact geometry, the same approach can be extended to more complex loading geometries for which no analytical model is available. Depending on the geometry and the application, different quantities extracted from the colour image, such as the mean or maximum hue change, can be calibrated against the applied force or pressure.

\subsection{Temporal Resolution}\label{sec:time resolution}

\begin{figure}[htbp]
\centering
\includegraphics[width=\columnwidth]{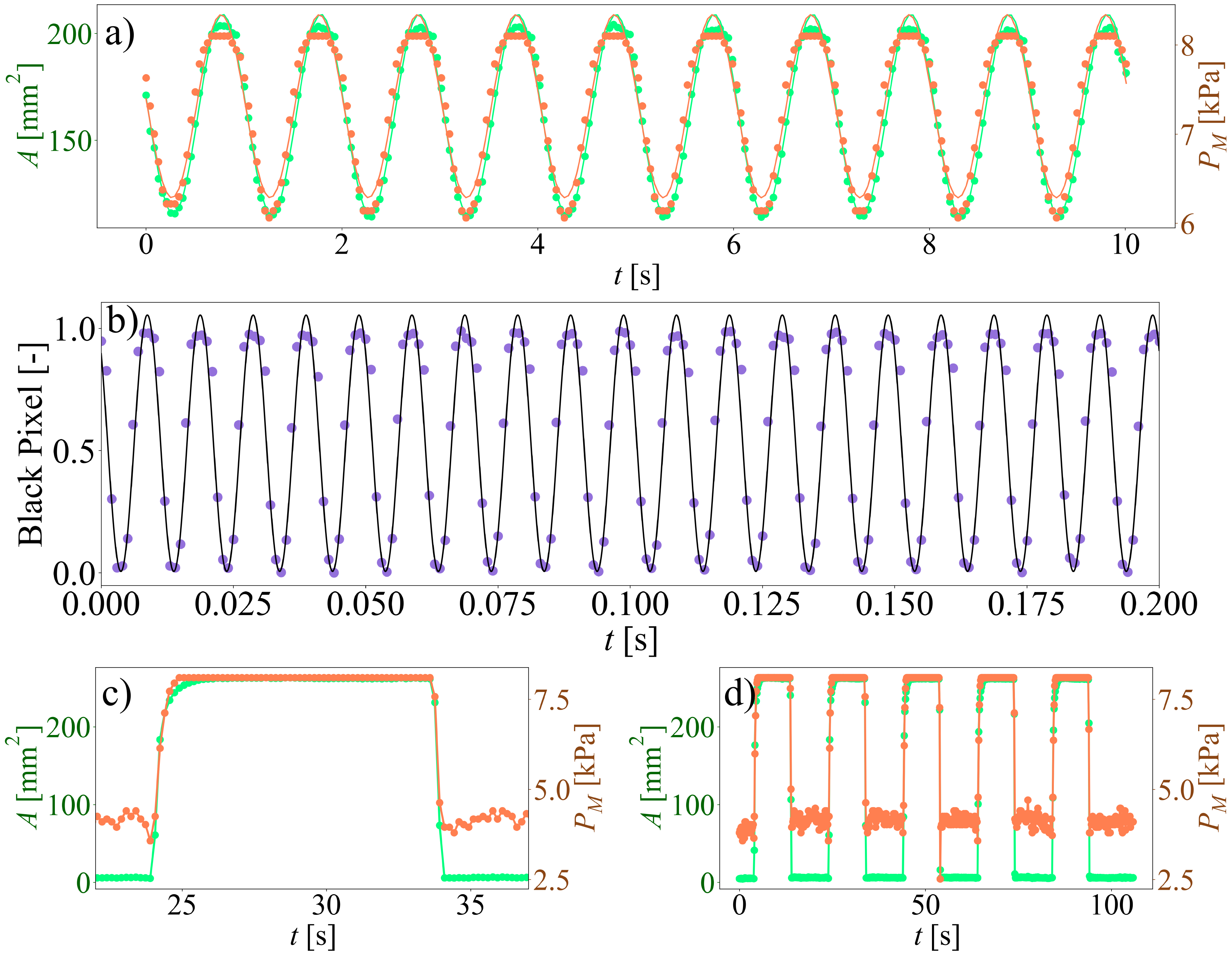}
\caption{\textbf{Temporal resolution:} \textbf{(a)} Maximum pressure $P_{max}$ and indentation area $A$ as a function of time for an oscillation frequency of 1\,Hz. Colored circles are data while solid lines are fits of frequency $0.99\pm0.01$\,Hz. \textbf{(b)} Number of black pixels as a function of time; images were recorded using a high-speed camera while the indenter oscillated at 100\,Hz. Purple circles are data while the solid line is a fit of frequency $100.{1}\pm0.2$\,Hz. \textbf{(c)} Maximum pressure and indentation area as a function of time for $5$ indentations of 10\,s each.}
\label{fig:timeres}
\end{figure}

The temporal response of the sensor is characterized through two complementary experiments. In the first, a cylindrical indenter is driven in sinusoidal oscillation at 1\,Hz and the sensor response is monitored with the color camera. As shown in Fig.~\ref{fig:timeres}a, both the maximum pressure $P_M$ and the contact area $A$ oscillate periodically in time. Fitting a sinusoidal function to each signal returns an oscillation frequency of $0.99 \pm 0.01$\,Hz, in agreement with the imposed drive. Crucially, both signals remain stationary over many cycles, confirming that the deformation is fully reversible in both the $z$-direction (layer spacing) and the $xy$-plane (contact area). The same experiment is repeated at 100\,Hz, beyond the frame rate of the color camera. A high-speed monochrome camera is used instead: the indenter is driven to a depth sufficient to shift the Bragg wavelength into the ultraviolet, rendering the compressed region fully black, and the number of black pixels is tracked as a function of time. The result is shown in Fig.\,\ref{fig:timeres}b. A sinusoidal fit returns a frequency of $100.1 \pm 0.1$\,Hz, demonstrating that the optical response of the sensor can resolve loading oscillations at least up to 100 Hz. The amplitude of the signal remains constant over the entire acquisition, demonstrating the stability and reproducibility of the optical response at this loading rate.

To further investigate potential hysteretic effects arising from poroelastic relaxation or solvent leakage, a series of $5$ successive indentation cycles is imposed with the rheometer using a cylindrical indenter. The indenter is brought into contact for 10\,s and then retracted for 10\,s, and both $P_{max}$ and $A$ are recorded throughout, as shown in Fig.\,\ref{fig:timeres}c--d. Both quantities reproduce identically across all cycles, with no measurable drift in the response. The relaxation of the gel is faster than the temporal resolution imposed by the approach and retraction of the rheometer. The same behavior is observed when the contact duration is doubled to 20 s. These observations support the description of the sensor response as predominantly elastic, with dissipative effects expected to play a minor role under the loading conditions investigated.

\section{Examples of Applications}

\subsection{Shape Detection}

\begin{figure}[htbp]
\centering
\includegraphics[width=\columnwidth]{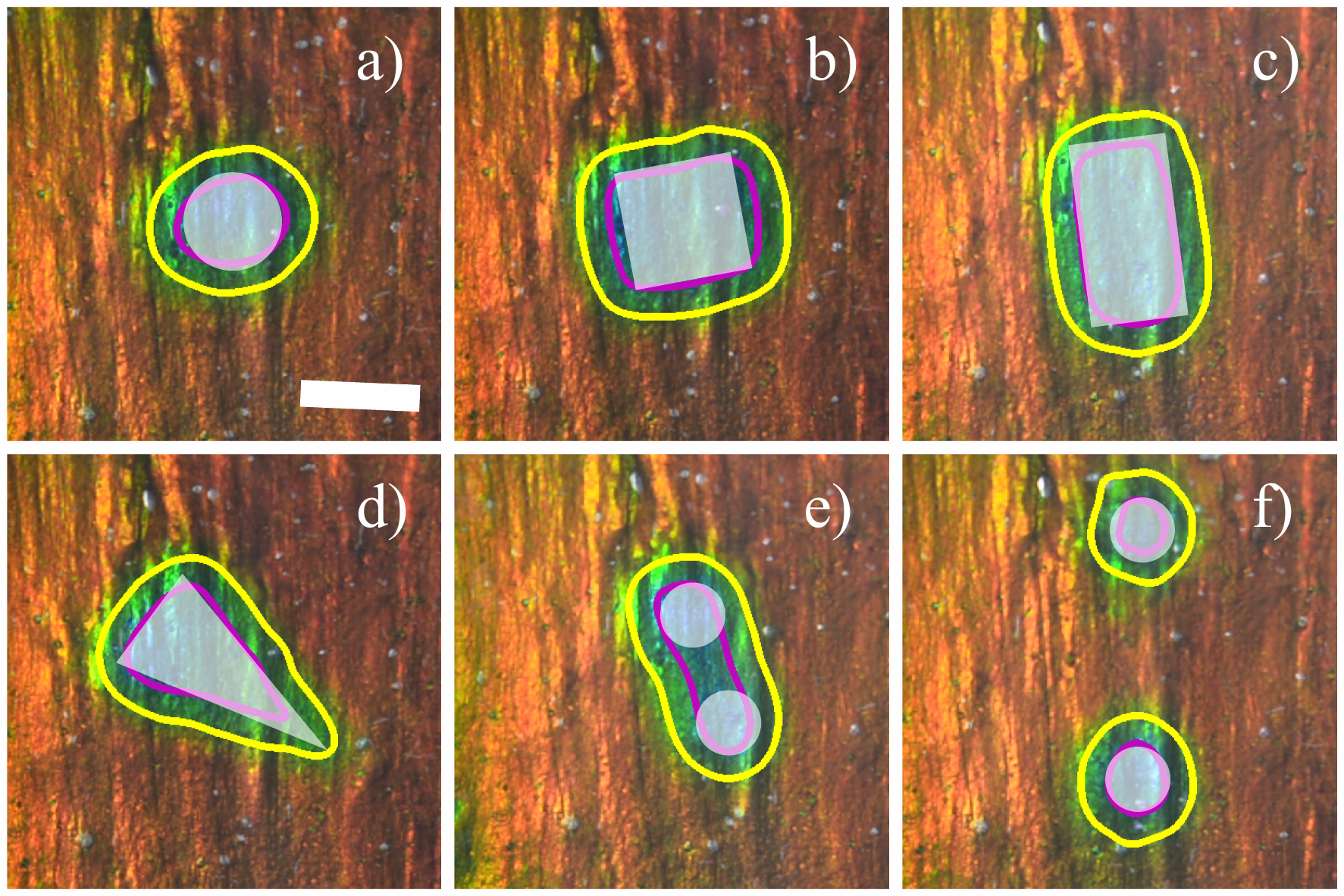}
\caption{\textbf{Different indenter shapes:} Images of the device deformed by indenters with different geometries for \textbf{(a)} cylinder with a radius of 10\,mm; \textbf{(b)} square with a side length of 10\,mm; \textbf{(c)} rectangle with side lengths of 10\,mm and 17\,mm; \textbf{(d)} triangle with a base of 7\,mm and a height of 17\,mm; \textbf{(e)} two cylinders with a radius of 2.5\,mm separated by 10\,mm; \textbf{(f)} two cylinders with a radius of 2.5\,mm separated by 20\,mm. The yellow perimeter corresponds to the indentation contour at half height, the purple one to the countour corrected by $l_{\mathrm{eff}}$ and the white shaded areas correspond to the real indenter surface.}
\label{fig:differentshapes}
\end{figure}

We first test the pressure sensor's capability of spatially resolving surface contact in the $x$--$y$ plane. This application is of particular interest for contact mechanics, since it allows the contact shape to be inferred from the measured contact profile. To do so, we indent the sensor with six different indenters, as shown in Fig.~\ref{fig:differentshapes}. For each, we detect the iso-contour at half of the maximum indentation profile (yellow solid line). Due to the bending of the membrane, the deformation of the gel  extends beyond the actual contact area, over a lateral distance characterized by $\ell_\mathrm{eff}$. To recover the shape of the indenter, we therefore shift this contour inwards by a distance $\ell_\mathrm{eff}=1.77$~mm, as determined in Section~3.2. Remarkably, we find that this perimeter closely matches the indenter shape, represented by the white shaded area. The figure also highlights the main limitation of the device in terms of lateral spatial resolution: the largest discrepancies are observed at sharp corners (Fig.~\ref{fig:differentshapes}b,d) and when the distance between neighbouring contact edges becomes comparable to 
$\ell_\mathrm{eff}$, as in the case of closely spaced indenters 
(Fig.~\ref{fig:differentshapes}d).

\subsection{Rheology with a Deformable Substrate}

\begin{figure}[htbp]
\centering
\includegraphics[width=\columnwidth]{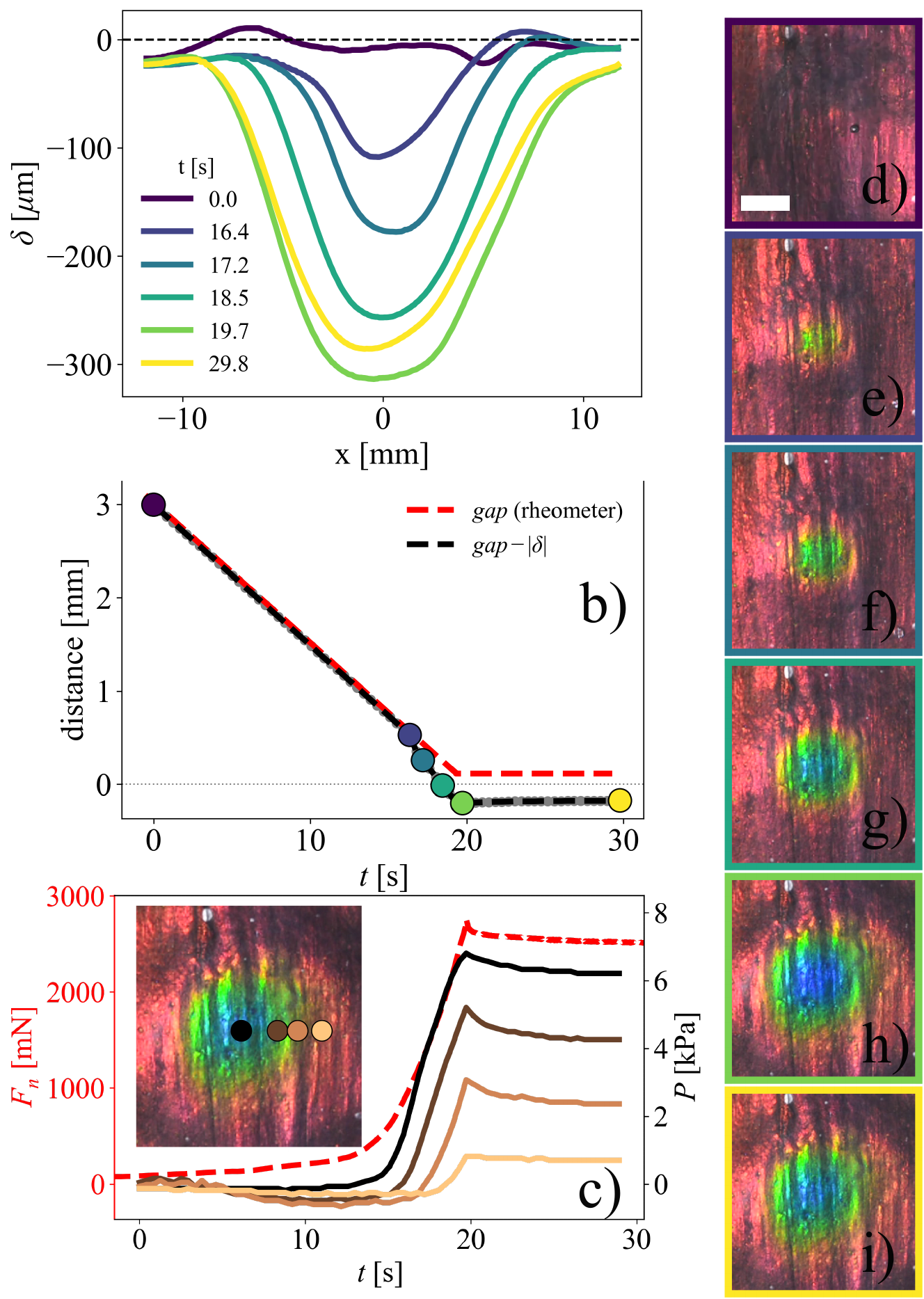}
\caption{\textbf{Squeeze flow:} \textbf{(a)} Indentation profile of a complex fluid compressed by a rheometer plate on the upper PDMS membrane of the pressure sensor; different colors indicate different experimental times, corresponding to panels d--i. \textbf{(b)} Nominal displacement (red dashed line) and maximum indentation $\delta$ (black dashed line) as a function of time. Colored symbols correspond to panels d--i. \textbf{(c)} Normal force measured by the rheometer (red dashed line) and pressure (solid lines) as a function of time. Different colors of the pressure curves correspond to different points in space, indicated in the inset by the circles. \textbf{(d)--(i)} Image sequence of a squeeze flow experiment on the pressure sensor.}
\label{fig:squeeze_flow}
\end{figure}

As mentioned in the introduction, a largely unexplored class of experiments in the field of soft matter involves the interaction between complex fluids (under compression, shear, etc.) and soft deformable substrates. A key difficulty in such systems is that the local deformation of the substrate, which determines the geometrical boundary conditions experienced by the fluid, is generally not known, while the associated pressure field remains inaccessible. Here, we demonstrate the potential of our pressure sensor for such experiments using squeeze flow as a representative example.

The experiment is performed by depositing a cylindrical volume of a skin care formulation, a complex fluid with $G' = 7500$\,Pa and $G'' = 3200$\,Pa in a range 0.1$\leq\omega\leq$10 rad/s of rotational velocity, onto the sensor surface using a metallic ring of $4$\,mm inner diameter and $1.5$\,mm height as a mold. The rheometer's upper plate, which is rough, is then lowered at a constant velocity $v = 150\,\mu\text{m/s}$ and subsequently held fixed to allow the fluid to relax; Fig.~\ref{fig:squeeze_flow}b shows the displacement profile of the rheometer plate. Simultaneously, we record images of the pressure sensor, shown in Fig.~\ref{fig:squeeze_flow}d--i. To better visualize and quantify the deformation and pressure profile on the mechanochromic gel, we first show the evolution of the indentation profile in Fig.~\ref{fig:squeeze_flow}a. Up to $t = 19.7$\,s, corresponding to the phase in which the indenter is still approaching the lower plate and thus squeezing the fluid, the contact profile expands both laterally and vertically. Remarkably, however, by $t = 29.8$\,s, corresponding to the end of the relaxation, the profile has become both shallower and more narrow, indicating that the fluid has relaxed the applied stress. During relaxation, the fluid is expected to continue to spread outwards, leading to the observed decrease in pressure. The apparent narrowing of the deformation profile arises because the increasingly thin outer regions exert a pressure below the detection threshold of the sensor.

In Fig.~\ref{fig:squeeze_flow}b we show the comparison between the apparent gap imposed by the rheometer and the maximum indentation $|\delta|$ measured by the pressure sensor. This measurement provides information that is not accessible from the rheometer alone: because the substrate deforms, the apparent gap between plates underestimates the actual gap in which the flow takes place.  The nominal gap decreases down to $110~\mu$m and then remains constant, while $|\delta|$ first increases abruptly and then, after reaching its maximum, decreases, also showing the relaxation observed in Fig.~\ref{fig:squeeze_flow}a. Finally, in Fig.~\ref{fig:squeeze_flow}c we compare the force measured by the rheometer and the spatially resolved pressure measured by our device. To understand how the pressure signal builds up we record the pressure evolution with time at different spatial positions. Remarkably, we observe that the curves display a qualitatively self-similar shape across the different positions on the sensor, with a sharp increase followed by relaxation. A full characterization of this phenomenon is beyond the scope of this work; nevertheless, this experiment illustrates the two complementary quantities made accessible by our sensor: the deformation of the compliant substrate, which provides the actual geometrical boundary condition experienced by the fluid, and the spatially resolved pressure field, which reveals how pressure propagates and relaxes across the contact region.

\subsection{Trajectory Tracking and Friction Measurement}

\begin{figure}[htbp]
\centering
\includegraphics[width=\columnwidth]{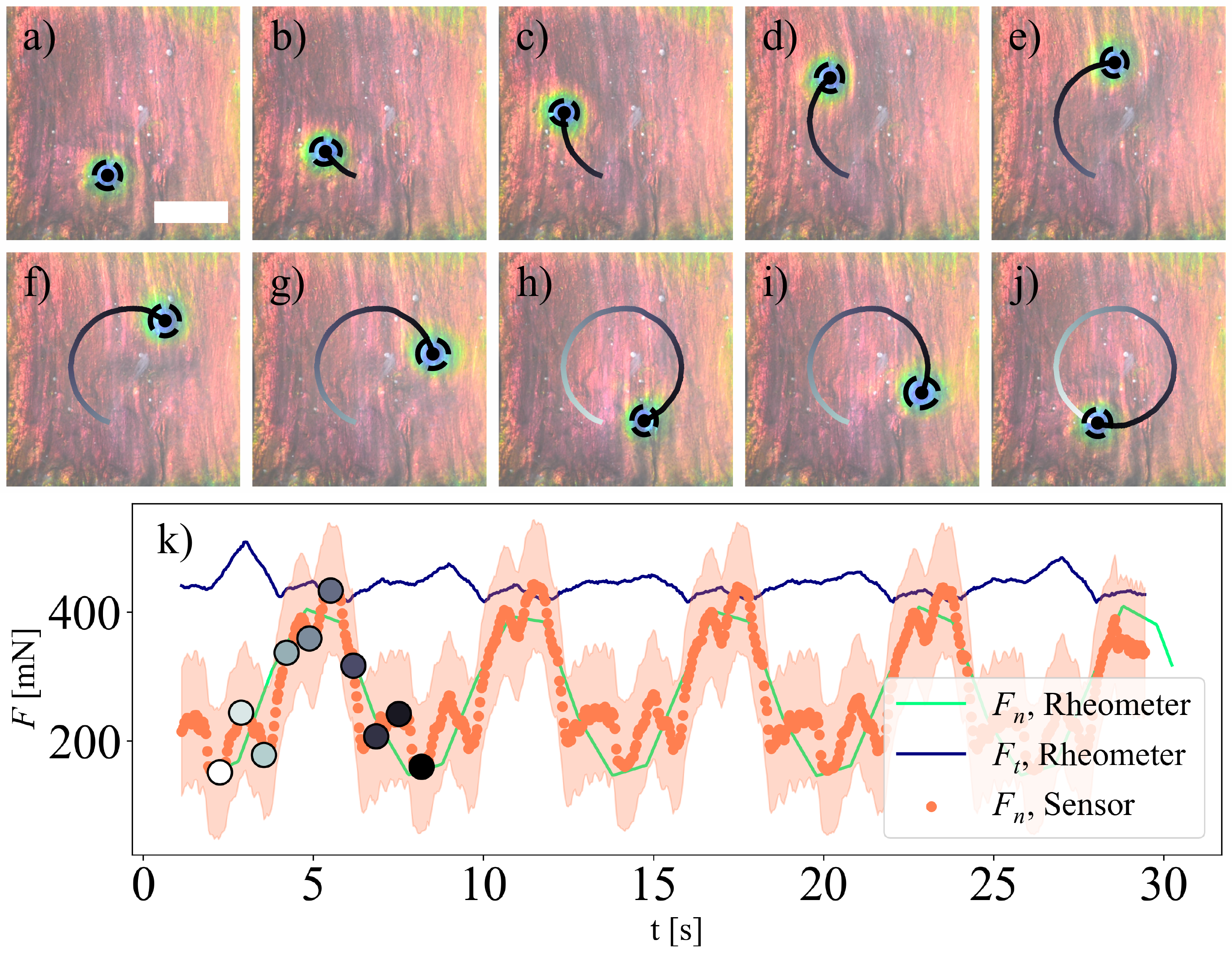}
\caption{\textbf{Translating Sphere: (a--j)} Image sequence of a spherical indenter translating on the device. A semi-transparent overlay is used to superimpose the region corresponding to an indentation of 118\,$\mu$m (dashed line), as well as the trajectory followed by the finger (solid line). Color indicates early stages (black) to latest stages (white). Images of the raw data are set in the background. \textbf{(k)} Normal and tangential forces as a function of time $t$: orange symbol corresponds to data from the pressure sensor while the green line corresponds to the rheometer.}
\label{fig:rot_sphere}
\end{figure}

Soft-substrate tribology is widely investigated, and our pressure sensor can simultaneously track the position and normal pressure of a moving contact, which, when combined with shear-force measurements, enables the determination of friction coefficients, even on non-homogeneous or uneven substrates. 
To demonstrate this, a metallic sphere is attached to the rheometer upper plate at a fixed offset from the axis of rotation, and the axis is driven at a constant angular velocity of $10$\,rpm.  As shown in Fig.~\ref{fig:rot_sphere}, the indented region traces a circular path, and the signal oscillates periodically in time. These periodic oscillations are due to small imperfectins in the alignment of the device.

From the sensor signal we see that the sphere returns to the same position after each full revolution, maintaining a consistent trajectory over the entire duration of the experiment, confirming both the positional accuracy and the cycle-to-cycle repeatability of the sensor. From the measured maximum pressure and deformed area (as done previously), we obtain the normal force as a function of time, which agrees well with that measured simultaneously by the rheometer (Fig.~\ref{fig:rot_sphere}). In our case, both the maxima and minima of the two signals coincide in time. However, with the pressure sensor we observe more pronounced fluctuations in the signal, which we attribute to the higher time resolution with which images were acquired compared to the data points recorded by the rheometer. By fitting the radius of rotation of the indenter, the torque measured by the rheometer can be converted into a shear force, yielding a dynamic friction coefficient of $\mu = 1.5 \pm 0.2$. This value lies within the range reported for dry elastomer friction against rigid surfaces, $\mu\sim1$, which depends on sliding velocity and surface roughness~\cite{grosch1963relation}.

Compared with the normal force measured by the rheometer, the full-field measurement provided by our sensor allows force variations to be associated with their position along the trajectory, providing access to spatial heterogeneities of the substrate. In addition, the shape of the contact region and the local deformation and pressure profiles provide information on the contact mechanics. This capability could be further enhanced by reducing the thickness or stiffness of the PDMS membrane, thereby improving the spatial resolution of the sensor.

\subsection{Human Finger Sliding}

\begin{figure}[htbp]
\centering
\includegraphics[width=\columnwidth]{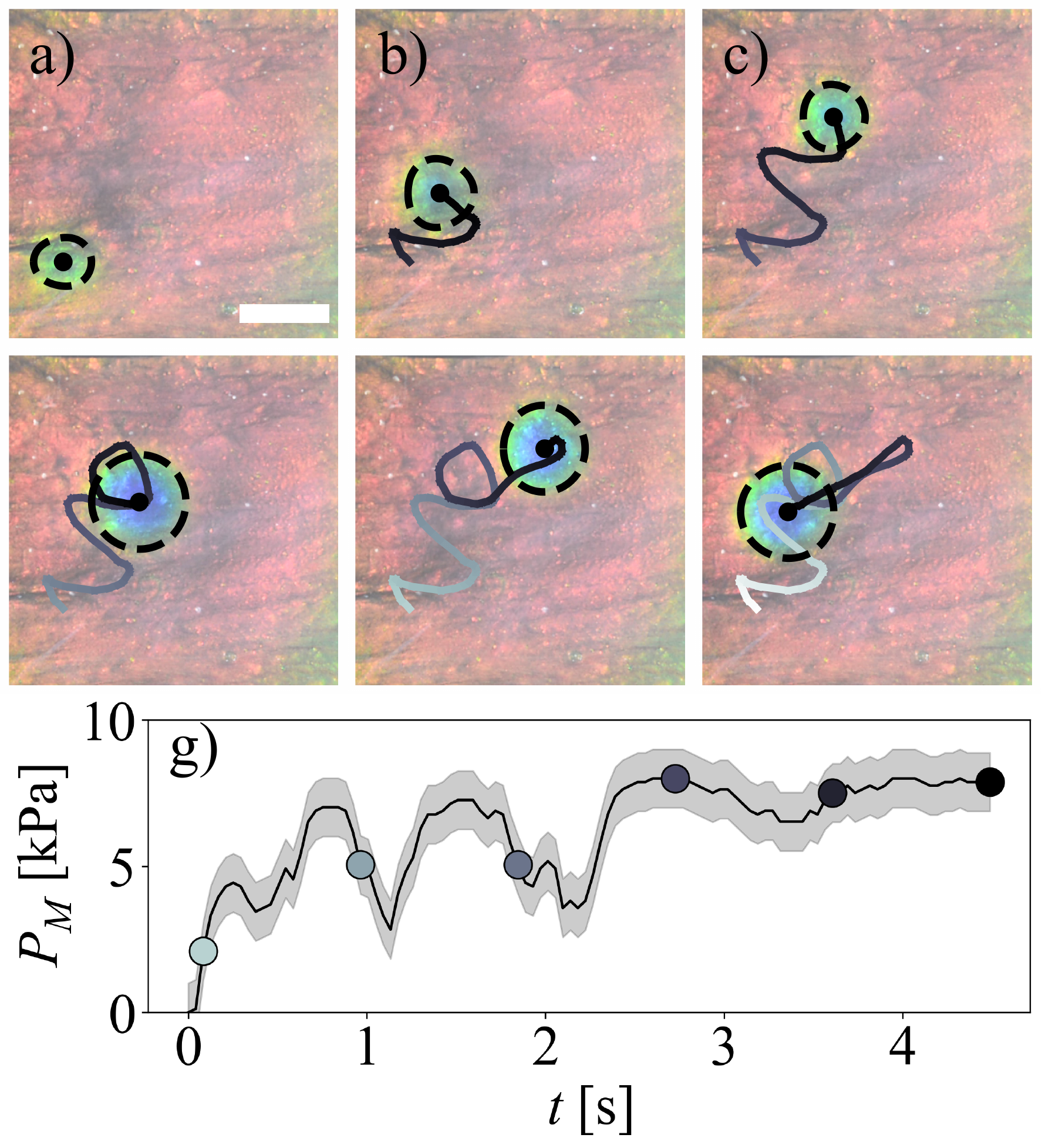}
\caption{\textbf{Finger sliding on the device:} \textbf{(a)--(f)} Image sequences of the device deformed by a human finger. A semi-transparent overlay is used to superimpose the region corresponding to an indentation of 118\,$\mu$m (dashed line), as well as the trajectory followed by the finger (solid line). \textbf{(g)} Maximum pressure $P_{\mathrm{M}}$ as a function of time $t$; the black solid line represents all data points, while the colored circles correspond to the points shown in the previous images. }
\label{fig:finger}
\end{figure}

Finally, the sensor is tested under conditions directly relevant to in vivo cosmetic applications, where stress is applied directly by a human, no information on the applied force is available a priori, and both the trajectory and the applied pressure can be highly irregular. To test this, a human finger is slid across the sensor surface, lubricated with oil to suppress stick-slip adhesion. The results are shown in Fig.~\ref{fig:finger}. First, the trajectory of the finger is irregular and non-periodic, yet the sensor tracks it continuously without loss of signal, demonstrating robust performance under uncontrolled, realistic loading. Second, the contact region, defined by the iso-pressure contour at $P = 5$\,kPa, evolves in position, size, and shape over time, reflecting simultaneous changes in contact location, applied normal force, and finger orientation. Third, the maximum pressure $P_M$, shown in Fig.~\ref{fig:finger}g, varies non-monotonically in time, further confirming that the finger modulates pressure throughout the sliding motion. Taken together, these observations demonstrate that the sensor simultaneously resolves contact position, contact geometry, and normal pressure in two dimensions and in time while its pressure range and spatial resolution are well matched to the characteristic force and length scales of human contact. This capability opens the door to quantitatively characterize manual interactions with soft surfaces, including cosmetic application techniques and variations in gestures across individuals and populations.

\section{Conclusions}

In this work, we have presented a novel pressure sensor based on a mechanochromic hydrogel that encodes local normal pressure as a spatially continuous colour change, readable by a standard RGB camera. The device, with an active area of $5\,\text{cm}\times5\,\text{cm}$, combines full-field spatial resolution with a temporal bandwidth of at least $100$\,Hz, and its pressure range and spatial resolution can be tuned through the the thickness and stiffness of the encapsulating thin PDMS membrane. The absence of embedded electronics and the purely optical readout make the sensor inherently compatible with wet, deformable and biologically relevant interfaces. The calibration procedure, cross-validated against a hyperspectral camera, provides a direct and quantitative mapping from color to local gel compression and, through a mechanical calibration, to the pressure field in the gel. For practical applications, a simpler calibration procedure allows the colour to be directly related to the applied pressure for a given loading geometry.

We rationalize the mechanical response of the sensor with a simple model of two elastic layers: a membrane that bends and compresses, resting on a compressible gel. The model shows that the PDMS membrane spreads the applied load over the gel. This spreading allows higher pressures to be measured at the expense of spatial resolution, while the dynamic range remains unchanged. Both the accessible pressure range and the spatial resolution are characterized by a single effective elastic length, set by the stiffness and thickness of the membrane and of the gel. This provides simple design rules for two-layer pressure sensors, which can be tailored to the pressure range and spatial resolution required by a given application.

The versatility of the platform is demonstrated through four distinct experiments. Indentation with geometrically varied rigid indenters demonstrates that the contact shape can be recovered by accounting for the lateral spreading of the deformation, a capability of central importance in contact mechanics. A squeeze-flow experiment with a skin care formulation illustrates the ability of the sensor to monitor the spatiotemporal evolution of pressure during the flow of a complex fluid between a rigid plate and a compliant substrate, a configuration beyond the reach of conventional rheometry, with numerous applications in food and cosmetic science. A translating sphere, with simultaneous torque measurement, shows how the device can be used in tribology experiments, providing local friction information that is inaccessible to conventional tribometers, which report only bulk, averaged friction. Finally, the sliding of a lubricated human finger across the sensor surface shows that the device simultaneously resolves contact location, contact geometry and normal pressure under realistic, uncontrolled loading conditions, directly addressing the challenge of soft tactile sensing at a compliant bio-interface.

Taken together, these results establish the sensor as a versatile metrological tool at the intersection of rheology, tribology and soft matter physics. Its sensitivity to low pressures and its millimetre-scale spatial resolution are well matched to the characteristic force and length scales of soft contacts and complex-fluid applications. Its ability to map spatially resolved pressure fields on a deformable substrate opens new experimental avenues for studying the elastohydrodynamic coupling between viscoelastic fluids and soft deformable substrates. This work also opens several perspectives, in soft robotic sensing, in extending the accessible pressure range through membrane design, and in developing quantitative rheological and tribological measurements of complex fluids and soft contacts on compliant substrates, as in the application of cosmetic formulations to the skin.

\section*{Conflicts of interest}
G. S. L., V. W., R. S.  and O. A.  are L'Or\'eal researchers engaged in the research activities. 

\section*{Data availability}
The data plotted in the figures of this article are openly available on Zenodo at \url{https://doi.org/10.5281/zenodo.25459413}.

\section*{Acknowledgements}
This work was funded by L'Or\'eal. We thank L.~Quartier and A.~Fourgeaud of the PMMH workshop for their help in building the setup; E.~Porath, R.~Cheng, C.~Creton, J.~D.~McGraw, A.~Fins-Carreira, A.~Colin, B.~Sarkar, J.~Bico and S.~Aime for insightful discussions; and S.~Levy for gestural assistance. We also gratefully acknowledge the ongoing technical contribution of the IPGG Technological Platform (joint service unit CNRS UAR~3750). J.P.G. thanks JSPS for KAKENHI grant JP22K21342 and J-PEAKS grant JPJS00420230001.

\bibliographystyle{unsrtnat}
\bibliography{references}

\end{document}